\documentclass[journal]{IEEEtran}
\usepackage{textcomp,amsfonts,xcolor}
\usepackage{amsmath,amssymb,mathrsfs,graphicx,booktabs,multirow,array,float}
\usepackage{cite,xurl,changepage,placeins}
\usepackage[hidelinks]{hyperref}

\begin{document}
\title{Preservation of movement representations in sparse upper limb motion through context-aware Bayesian reconstruction}
\author{Tianbin~Hu\textsuperscript{1,2}, Qingqi~Zhang\textsuperscript{3}, Yaqun~Wang\textsuperscript{4}, Lin~Li\textsuperscript{5}, Hongtao~Liu\textsuperscript{6}, Peng~Yu\textsuperscript{7}, Guanying~Huo\textsuperscript{8}, and Ning~Ma\textsuperscript{3,9}%
\thanks{This research was supported by the National Natural Science Foundation of China under Grant Nos. 62571179 and U2441254; the Joint Fund Project of Tongde Hospital of Zhejiang Province and Hangzhou Institute of Medicine, Chinese Academy of Sciences (Grant Nos. 2025LHJJ06 and 2025LHJJ14); the Hangzhou Institute of Medicine, Chinese Academy of Sciences (Grant No. 2025QD44).}%
\thanks{\textsuperscript{1}College of Artificial Intelligence and Automation, Hohai University, Changzhou, 213200, Jiangsu, China.\enspace \textsuperscript{2}Zhejiang Provincial People's Hospital (Affiliated People's Hospital), Hangzhou Medical College, Hangzhou, 310014, Zhejiang, China.\enspace \textsuperscript{3}Hangzhou Institute of Medicine, Chinese Academy of Sciences, Hangzhou, 310018, Zhejiang, China.\enspace \textsuperscript{4}Department of Rehabilitation Medicine, Tongde Hospital of Zhejiang Province, Hangzhou, 310012, Zhejiang, China.\enspace \textsuperscript{5}Department of Rehabilitation Medicine, Zhejiang Hospital, Hangzhou, 310000, Zhejiang, China.\enspace \textsuperscript{6}School of Computer Science and Technology, Hangzhou Dianzi University, Hangzhou, 310018, Zhejiang, China.\enspace \textsuperscript{7}Hangzhou Xuzhishi Technology Co., Ltd., Hangzhou, 311199, Zhejiang, China.\enspace \textsuperscript{8}College of Information Science and Engineering, Hohai University, Changzhou, 213200, Jiangsu, China.\enspace \textsuperscript{9}Research Center for Psychological Sciences, Zhejiang University, Hangzhou, 310058, Zhejiang, China.}%
\thanks{Tianbin Hu and Qingqi Zhang contributed equally. Email: hutianbin@hhu.edu.cn and zhangqingqi@him.cas.cn.}%
\thanks{Corresponding authors: Guanying Huo (huoguanying@hhu.edu.cn) and Ning Ma (maning@him.cas.cn).}}
\maketitle
\begin{abstract}
Immersive virtual reality (VR) records head and hand motion during interactive tasks, but deriving proximal joint descriptors requires reconstructing unobserved shoulder and elbow motion. We developed an interpretable framework to evaluate whether sparse reconstruction preserves movement similarity and variation between participants. Movements were encoded using 24 descriptors spanning range of motion (ROM), angular velocity, equivalent muscle force and gravity utilization. Geometry-only and Bayesian reconstruction were compared using 2,400 NTU RGB+D sequences from 40 participants. Clinical associations were examined in 35 patients with stroke; 33 contributed to Fugl--Meyer Assessment (FMA) analyses. Bayesian reconstruction reduced shoulder and elbow localization errors and more closely reproduced reference similarity gradients across the full representation and all four descriptor domains. The mean person effect coefficient was closer to the reference for the full representation, with domain-dependent changes elsewhere. In patients, the Bayesian representation showed significant separation under FMA-median stratification overall and within ROM, angular velocity and selected shoulder motion descriptors. The framework complements localization accuracy by evaluating preservation of movement representations. Associations with FMA support further investigation for rehabilitation assessment.
\end{abstract}
\section{Introduction}\label{sec:introduction}

\IEEEPARstart{S}{troke} can impair upper limb movement through weakness, restricted joint excursion, abnormal coordination and compensatory strategies, limiting independence in daily activities \cite{Winstein2016,Krakauer2019}. Patients may reach a target by recruiting trunk motion even when shoulder and elbow coordination is impaired \cite{CirsteaLevin2000}. Consequently, task completion alone does not fully describe how the movement was performed. Clinical assessments such as the Fugl--Meyer Assessment (FMA) provide established measures of motor impairment \cite{FuglMeyer1975}, while quantitative movement analysis can describe changes in movement quality. Consensus recommendations emphasize combining kinematic and kinetic measurements to distinguish behavioral restitution from compensation and to characterize recovery after stroke \cite{Kwakkel2019}.

Joint excursion and movement speed are complementary aspects of this characterization. Reaching studies have documented reduced active joint ranges, slower movements and disrupted shoulder--elbow coordination after stroke \cite{CirsteaLevin2000}. Range of motion (ROM) describes the angular excursion used to execute a task, while angular velocity describes the rate of joint motion. Considering both distinguishes changes in movement amplitude from changes in execution speed. These descriptors belong to a broader set of kinematic measures used in stroke research, alongside trajectory, smoothness and coordination measures \cite{Schwarz2019}. Their relevance depends on the task and the joint motions being examined, motivating a movement representation integrating these complementary descriptors.

The mechanical requirements of movement provide another dimension. Producing a given movement involves forces and joint torques whose relationship to speed can be altered after stroke. Lum et al. found that maximal elbow torque production in the paretic limb declined with increasing movement velocity, with different patterns for flexion and extension \cite{Lum2004Torque}. This interaction motivates considering force-related quantities alongside excursion and speed. In this study, equivalent muscle force summarizes a mechanical quantity calculated from segment mass and acceleration under a specified limb model. Its role in the representation is to describe the modeled mechanical output associated with the recorded motion, complementing the kinematic descriptors.

Gravity is particularly relevant to proximal arm control because reaching requires both moving the limb and supporting its weight. In healthy movement, changes in arm kinematics across movement directions indicate that gravity is incorporated into movement planning \cite{Gaveau2016Gravity}. In stroke, Beer et al. showed that actively supporting the paretic arm against gravity reduced elbow extension speed and range, with effects that were not explained by proximal weakness or flexor--extensor strength imbalance \cite{Beer2007Gravity}. Sukal et al. further demonstrated that increasing shoulder abduction requirements reduced reaching work area in association with abnormal shoulder--elbow coupling \cite{Sukal2007Abduction}. These findings motivate including the mechanical contribution of gravity in upper limb descriptions. Here, gravity utilization expresses the relationship between dynamic and gravity-related power terms within the adopted model.

Routine rehabilitation assessment requires motion acquisition that is easy to deploy. Equipment costs, capture space, camera visibility and sensor preparation can constrain conventional optical, markerless and wearable approaches \cite{Slade2022OpenSenseRT,Jackson2023}, while setup and maintenance burdens can hinder sustained use at home \cite{Rony2024Wearables}. A recent scoping review documented the use and limitations of motion capture for upper limb assessment after stroke \cite{Fisher2026MotionCapture}. A comparison of inertial and markerless systems in stroke rehabilitation further highlighted the importance of acquisition efficiency and clinical usability \cite{Unger2026Usability}. Headset virtual reality (VR) combines immersive interaction with configurable virtual tasks and a compact physical setup, reducing dependence on a dedicated laboratory environment and facilitating flexible deployment \cite{Juan2023ImmersiveVR}. Our system uses a headset and two handheld controllers to record motion sequences for the head and both hands, yielding three observed locations without additional sensors on the shoulders or elbows. It also leaves proximal joint motion unobserved: shoulder and elbow trajectories must be reconstructed to calculate the descriptors above. The value of this sparse acquisition therefore depends on how well reconstruction retains the movement information used in rehabilitation assessment.

Evaluating this reconstruction requires examining both joint accuracy and the movement information carried into subsequent analysis. Localization and joint-angle errors quantify geometric agreement, but do not directly describe how reconstruction changes relationships among movements. Pairwise distances provide a means of characterizing the relational structure of multidimensional representations \cite{Schutt2023RepresentationalGeometry}. In sparse movement reconstruction, two complementary questions arise: whether movements retain their reference similarity structure, and whether variation between participants is retained. Examining both can reveal different responses to reconstruction across descriptor domains. Comparing deterministic geometric reconstruction with Bayesian inference incorporating anthropometric information and recent motion history provides a means of investigating these questions alongside localization accuracy.

Here, we present a framework for evaluating preservation of movement representations after sparse reconstruction. Its central contribution is the separate assessment of reference movement similarity and participant-associated variation within an interpretable 24-descriptor representation. Geometry-only and context-aware Bayesian reconstruction provide two conditions for examining these effects alongside shoulder and elbow localization errors. We then explore associations with FMA-based stratification in patients with stroke, with age as a demographic comparison. This links the evaluation of reconstructed trajectories to the movement information used in rehabilitation assessment.

\section{Data and Movement Descriptors}\label{sec:preliminary}

\subsection{Study datasets}

Two datasets supported complementary analyses. Public skeletal recordings provided reference kinematics for comparing reconstruction methods and evaluating preservation of movement representations. Clinical VR recordings were used to examine associations between reconstructed movement representations and impairment severity.

The public dataset was derived from NTU RGB+D \cite{Shahroudy2016NTU}. A balanced subset comprised 2,400 movement sequences from 40 participants and 60 human action classes, including daily activities, interpersonal interactions and whole body movements. Upper limb trajectories were extracted from the skeletal recordings to provide the reference kinematics. Head and bilateral hand trajectories were retained to simulate the three observed locations of the VR system. The complete action list is provided in Supplementary Table~S1, and the dataset is available for academic research under its official license.

The clinical cohort comprised 45 patients with stroke recruited from Zhejiang Provincial Tongde Hospital and Zhejiang Hospital. A VR headset and two handheld controllers recorded head and bilateral hand motion during horizontal, vertical and circular trajectory tracking tasks. Clinical recordings contained these sparse trajectories without simultaneous shoulder and elbow reference measurements. Complete VR recordings were available for 35 patients; FMA and severity analyses included 33 patients, and age analysis included 35. Demographic and clinical information included age, sex, affected side, lesion location and FMA scores. The study was approved by the Ethics Committee of Zhejiang Provincial Tongde Hospital (Approval No. 2025-46(K)) and the Ethics Committee of Zhejiang Hospital (Approval No. ZJHIRB-2025-227(K)); all participants provided written informed consent. Task details are provided in Appendix~\ref{sec:appendix_clinical_dataset}.

\subsection{Kinematic observations and angular definitions}
\label{sec:kinematic_representation}

Reference kinematics comprised seven joint trajectories from the public skeletal recordings: the head, bilateral shoulders, bilateral elbows and bilateral hands.
The three tracked locations were the head and both hands, with shoulder and elbow positions treated as unobserved. Clinical VR recordings supplied both position and orientation observations, as described in Appendix~\ref{sec:appendix_clinical_dataset}. Reconstruction combined these inputs with the estimated proximal joints to form the kinematic sequences used for subsequent descriptor calculation. The movement representation calculated from the reference trajectories is termed the \textbf{Baseline} representation, distinguishing the derived descriptors from the reference joint coordinates.

\begin{figure*}[!t]
    \centering
    \includegraphics[width=0.72\textwidth,height=0.68\textheight,keepaspectratio]{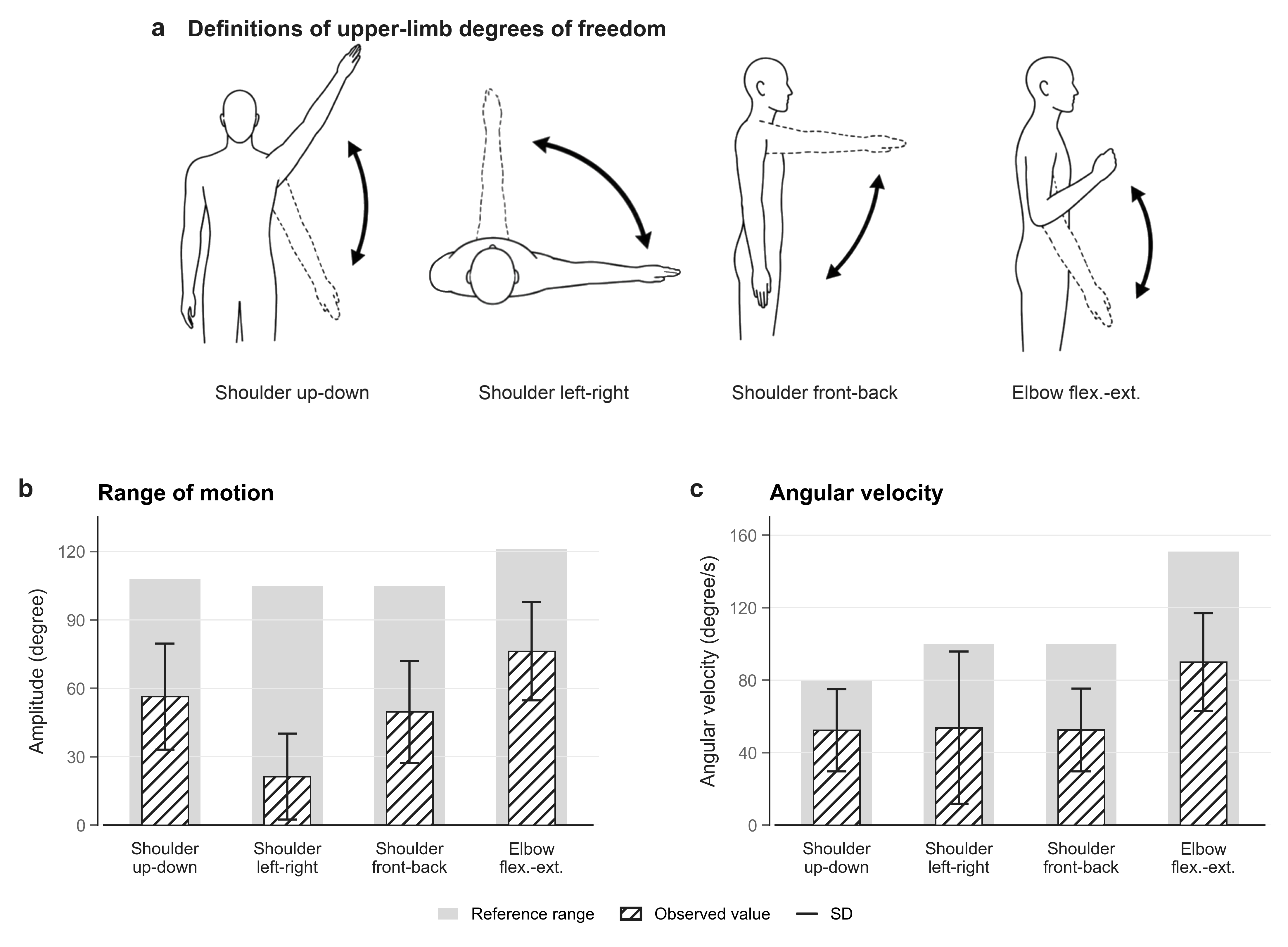}
    \caption{
    \textbf{Joint motion descriptors and reference movement summaries.}
    \textbf{a},
    The four angular descriptors used to characterize upper limb motion.
    \textbf{b,c},
    Observed ranges of motion (ROM) and angular velocities across the reference dataset.
    Gray regions indicate representative physiological reference ranges for healthy adults compiled from previous biomechanics and rehabilitation studies \cite{Gates2016,Gill2020,Zwerus2019,Winter2009}. Hatched bars denote the observed mean values and error bars indicate standard deviations across all participants and action classes.
    }
    \label{fig:kinematic_representation}
\end{figure*}

Four angular descriptors were calculated for each arm using the motion directions illustrated in Figure~\ref{fig:kinematic_representation}: shoulder elevation, shoulder horizontal motion, shoulder flexion-extension and elbow flexion-extension. The figure labels up-down, left-right and front-back correspond to shoulder elevation, shoulder horizontal motion and shoulder flexion-extension, respectively. Their angular trajectories provide the basis for ROM and angular velocity calculations, while the upper arm and forearm trajectories provide the inputs to the segment-based mechanical descriptors.

\subsection{Movement descriptors}
\label{sec:biomechanical_indicators}

Each movement was summarized using four descriptor domains: ROM, angular velocity, equivalent muscle force and gravity utilization. Together, these domains describe joint excursion, movement speed and segment-based mechanical quantities. Their mathematical definitions are provided in Appendix~\ref{secA}.

ROM was calculated as the difference between the maximum and minimum angle during a task. Angular velocity was summarized as the temporal mean of the absolute angular velocity for each angular descriptor. Equivalent muscle force was calculated from segment mass and the modeled acceleration components and summarized by its peak magnitude over time. Gravity utilization expresses the relationship between the dynamic and gravity-related power terms defined in the model.

Each arm contributed 12 descriptors: four ROM values, four angular velocity values, and one equivalent muscle force value and one gravity utilization value for each of the upper arm and forearm. Bilateral extraction therefore yielded 24 descriptors per movement: eight ROM, eight angular velocity, four equivalent muscle force and four gravity utilization values. These descriptors form the inputs to the movement representations constructed in Section~\ref{sec:movement_representation}.

\section{Reconstruction and Representation Evaluation}\label{sec:methods}

\subsection{Overview of the framework}

The framework reconstructs unobserved shoulder and elbow motion from sparse head and hand observations and extracts the movement descriptors defined in Section~\ref{sec:biomechanical_indicators}. Geometry-only reconstruction uses fixed head-derived shoulder anchors and deterministic geometric constraints, whereas Bayesian reconstruction jointly infers shoulder positions and arm configurations under anatomical and temporal priors. The resulting descriptors are standardized to construct movement representations, which are evaluated for joint localization accuracy, preservation of reference similarity structure and participant-associated variation, and exploratory clinical associations.

\subsection{Reconstruction from sparse observations}\label{sec:reconstruction}

Both methods reconstruct unobserved proximal joint motion from sparse observations. Geometry-only reconstruction uses deterministic segment-length constraints and a geometric rule for resolving elbow ambiguity, while Bayesian reconstruction jointly infers shoulder positions and arm configurations under probabilistic anatomical and temporal constraints.

\textbf{Head-derived proximal reference.}
Let $\mathbf{p}_{\mathrm{head},t}$ denote the observed head position, $\mathbf{e}_y=(0,1,0)^{\mathsf T}$ the upward vertical axis, $h_N$ the prescribed head-to-neck offset and $w_S$ the shoulder width. The estimated neck reference and nominal shoulder positions were
\begin{equation}
\widehat{\mathbf{p}}_{N,t}=\mathbf{p}_{\mathrm{head},t}-h_N\mathbf{e}_y,
\qquad
\mathbf{s}_{t}^{0,(r)}=\widehat{\mathbf{p}}_{N,t}+\frac{w_S}{2}\mathbf{R}_t\mathbf{a}_r,
\label{eq:head_derived_reference}
\end{equation}
where $\mathbf{a}_{R}=(1,0,0)^{\mathsf T}$ and $\mathbf{a}_{L}=(-1,0,0)^{\mathsf T}$ specify the right and left lateral directions, and $\mathbf{R}_t$ is the rotation used to orient the shoulder axis from the head orientation. The offset is applied along the global vertical axis, while the lateral shoulder direction is rotated. This construction supplies a nominal anatomical reference without requiring a neck sensor. Geometry-only reconstruction uses these nominal shoulder positions as fixed proximal anchors, whereas Bayesian reconstruction uses them as the centers of shoulder-position priors and jointly infers the shoulders and arm configurations. The observed head and hands and the estimated bilateral shoulders and elbows form the seven-point trajectory; the derived neck reference is an auxiliary quantity. The vector from this reference to the shoulder is used to construct the local reference frame for calculating shoulder angles.

\subsubsection{Geometry-only reconstruction}

Geometry-only reconstruction used prescribed upper-arm and forearm lengths, $l_{\mathrm{ua}}$ and $l_{\mathrm{fa}}$, and the fixed shoulder anchor $\widehat{\mathbf{p}}_{S,t}=\mathbf{s}_t^0$ defined above, with the arm index omitted for clarity. For one arm, let $d_t=\|\mathbf{p}_{H,t}-\widehat{\mathbf{p}}_{S,t}\|_2$ and $\mathbf{u}_t=(\mathbf{p}_{H,t}-\widehat{\mathbf{p}}_{S,t})/d_t$. The geometric construction used an effective hand target
\begin{equation}
\mathbf{p}_{H,t}^{*}=\widehat{\mathbf{p}}_{S,t}+d_t^{*}\mathbf{u}_t,
\qquad
|l_{\mathrm{ua}}-l_{\mathrm{fa}}|<d_t^{*}<l_{\mathrm{ua}}+l_{\mathrm{fa}},
\end{equation}
obtained by clipping the shoulder-to-hand distance to the reachable interval. A small positive margin avoided degenerate triangles. The observed hand coordinate was retained in the output trajectory; $\mathbf{p}_{H,t}^{*}$ was used only to construct the elbow. Consequently, exact segment-length constraints apply to the effective target when the observed hand is outside the reachable region.

The elbow-circle center and radius were
\begin{equation}
\begin{gathered}
a_t=\frac{l_{\mathrm{ua}}^2+(d_t^{*})^2-l_{\mathrm{fa}}^2}{2d_t^{*}},
\\
\mathbf{c}_t=\widehat{\mathbf{p}}_{S,t}+a_t\mathbf{u}_t,
\\
r_t=\sqrt{\max(l_{\mathrm{ua}}^2-a_t^2,0)},
\end{gathered}
\label{eq:geometric_elbow_circle}
\end{equation}
and the selected elbow was $\widehat{\mathbf{p}}_{E,t}=\mathbf{c}_t+r_t\mathbf{n}_t$, where $\mathbf{n}_t$ is a unit vector perpendicular to $\mathbf{u}_t$. These constraints define a circle of feasible elbow locations rather than a unique point. The previous elbow direction was projected onto this plane to select a continuous configuration; a prescribed side-dependent direction was used for initialization or a degenerate projection, with coordinate-axis fallbacks. The candidate sign closest to the previous elbow was retained. This continuity rule selects a configuration from the feasible elbow circle.

The resulting kinematic sequence combined the observed head and hands with the estimated shoulders and elbows. Movement descriptors were extracted using the same procedure as for the reference and Bayesian trajectories.

\subsubsection{Bayesian reconstruction}

Bayesian reconstruction jointly estimates shoulder position and arm configuration. Omitting the arm index, the latent state is
\begin{equation}
\mathbf{z}_t=(\mathbf{s}_t^{\mathsf T},\alpha_t,\beta_t,\phi_t,\theta_t,
L_{\mathrm{ua},t},L_{\mathrm{fa},t})^{\mathsf T},
\label{eq:joint_arm_state}
\end{equation}
where $\mathbf{s}_t\in\mathbb{R}^3$ is the shoulder position, $\alpha_t$ and $\beta_t$ define the upper-arm direction, $\phi_t$ defines the elbow bending plane, and $\theta_t$ is the internal elbow angle. The segment lengths are collected in $\mathbf{L}_t=(L_{\mathrm{ua},t},L_{\mathrm{fa},t})^{\mathsf T}$, and the directional parameters in $\boldsymbol{\eta}_t=(\alpha_t,\beta_t,\phi_t)^{\mathsf T}$. Movement descriptors were calculated from the reconstructed coordinates. Segment lengths were estimated per frame within prescribed bounds.

Let $\mathbf{y}_t=\mathbf{p}_{H,t}$ denote the observed hand position and $\mathbf{h}_t$ the observed head pose. The joint posterior is
\begin{equation}
\begin{split}
p(\mathbf{z}_t\mid\mathbf{y}_t,\mathbf{h}_t,\mathcal{H}_t,H,G)
\\ &\propto p(\mathbf{y}_t\mid\mathbf{z}_t)
 p(\mathbf{s}_t\mid\mathbf{h}_t,H,G)\\
&\times p(\mathbf{L}_t\mid H,G)
 p(\theta_t\mid\mathcal{H}_t)
\\ &\quad p(\boldsymbol{\eta}_t\mid\mathcal{H}_t)\,\psi(\mathbf{z}_t),
\end{split}
\label{eq:bayesian_posterior}
\end{equation}
where $\mathcal{H}_t$ is recent motion history, $H$ is height, $G$ is sex and $\psi$ is the configuration factor defined below. Priors constrain the non-unique configurations compatible with the sparse observations.

\textbf{Shoulder-position prior.}
The nominal shoulder position $\mathbf{s}_t^0$ from Equation~\eqref{eq:head_derived_reference} defines the prior center:
\begin{equation}
p(\mathbf{s}_t\mid\mathbf{h}_t,H,G)
=\mathcal{N}(\mathbf{s}_t;\mathbf{s}_t^0,\boldsymbol{\Sigma}_S).
\label{eq:shoulder_prior}
\end{equation}
The covariance $\boldsymbol{\Sigma}_S$ represents uncertainty in the head-to-shoulder relationship.

\textbf{Anthropometric length prior.}
Upper-arm and forearm length priors were derived from anthropometric statistics and adjusted for height and sex. For segment length $L$,
\begin{equation}
\begin{aligned}
\mu_{\mathrm{adj}}&=\mu_{\mathrm{base}}\left(1+\rho_H\frac{H-H_{\mathrm{ref}}}{H_{\mathrm{ref}}}\right),
&\mu_L&=r_G\mu_{\mathrm{adj}},\\
\sigma_L&=\sigma_{L,0}\left(0.8+0.4\left|\frac{H-H_{\mathrm{ref}}}{H_{\mathrm{ref}}}\right|\right).
\end{aligned}
\end{equation}
Here $\mu_{\mathrm{base}}$ and $\sigma_{L,0}$ are the baseline mean and standard deviation, $H_{\mathrm{ref}}$ is the reference height, $\rho_H$ controls height sensitivity and $r_G$ is the sex-specific correction. Lengths and their standard deviations use the same units. The resulting length prior was represented by a Gaussian distribution,

\begin{equation}
p(L\mid H,G)
=
\frac{1}{\sqrt{2\pi}\sigma_{L}}
\exp
\left[
-\frac{(L-\mu_{L})^{2}}{2\sigma_{L}^{2}}
\right].
\label{eq:length_prior}
\end{equation}
Independent priors of this form were constructed for $L_{\mathrm{ua},t}$ and $L_{\mathrm{fa},t}$, yielding
$p(\mathbf{L}_t\mid H,G)
=
p(L_{\mathrm{ua},t}\mid H,G)
p(L_{\mathrm{fa},t}\mid H,G)$.

\textbf{Context-aware angle prior.}
The temporal prior for the internal elbow angle uses the first and second differences

\begin{equation}
\operatorname{trend}_{t}
=
\theta_{t-1}-\theta_{t-2},
\end{equation}
and

\begin{equation}
\delta^{(2)}_t
=
(\theta_{t-1}-\theta_{t-2})
-
(\theta_{t-2}-\theta_{t-3}),
\end{equation}
to predict the current angle:

\begin{equation}
\mathbb{E}(\theta_t\mid\mathcal{H}_{t})
=
\theta_{t-1}
+
0.85\,\operatorname{trend}_{t}
+
0.30\,\delta^{(2)}_t.
\label{eq:angle_prediction}
\end{equation}
The prior variance combines baseline uncertainty with the variance of the five preceding angles:

\begin{equation}
\sigma_{\mathrm{adapt}}^{2}
=
0.6\,\sigma_{\theta,0}^{2}
+
0.4\,\operatorname{Var}
\left(
\theta_{t-5:t-1}
\right).
\label{eq:adaptive_variance}
\end{equation}
With baseline angular standard deviation $\sigma_{\theta,0}$, the temporal prior is

\begin{equation}
p(\theta_t\mid\mathcal{H}_{t})
=
\frac{1}{\sqrt{2\pi}\sigma_{\mathrm{adapt}}}
\exp
\left[
-\frac{
\left(
\theta_t-\mathbb{E}(\theta_t\mid\mathcal{H}_{t})
\right)^2
}{
2\sigma_{\mathrm{adapt}}^{2}
}
\right].
\label{eq:angle_prior}
\end{equation}
Separate angle histories were maintained for the two arms. Temporal continuity of the directional parameters was represented by a local Gaussian prior,
\begin{equation}
p(\boldsymbol{\eta}_t\mid\mathcal{H}_t)
\propto\exp\!\left[-\frac{1}{2}
\Delta\boldsymbol{\eta}_t^{\mathsf T}
\mathbf{Q}_{\eta}^{-1}\Delta\boldsymbol{\eta}_t\right],
\label{eq:direction_prior}
\end{equation}
where $\Delta\boldsymbol{\eta}_t$ is the local angular difference from the preceding inferred configuration, with periodic coordinates compared using wrapped differences. The covariance $\mathbf{Q}_{\eta}$ controls directional variation between successive frames.

\textbf{Coordinate prediction and observation likelihood.}
The two-segment forward kinematic model uses the upper-arm unit direction
\begin{equation}
\mathbf{u}_t=
\begin{bmatrix}
\cos\beta_t\cos\alpha_t\\
\sin\beta_t\\
\cos\beta_t\sin\alpha_t
\end{bmatrix}.
\label{eq:upper_arm_direction}
\end{equation}
Choose a reference unit axis $\mathbf{k}$ not parallel to $\mathbf{u}_t$ and define an orthonormal basis of the plane perpendicular to $\mathbf{u}_t$ by
\begin{equation}
\mathbf{a}_t=\frac{\mathbf{k}-(\mathbf{k}^{\mathsf T}\mathbf{u}_t)\mathbf{u}_t}
{\|\mathbf{k}-(\mathbf{k}^{\mathsf T}\mathbf{u}_t)\mathbf{u}_t\|_2},
\qquad
\mathbf{b}_t=\mathbf{u}_t\times\mathbf{a}_t.
\end{equation}
The global vertical axis supplies the reference, with a coordinate-axis fallback near parallel alignment. Temporal comparisons use a consistent local basis; when the basis changes, the bending-plane coordinate is transformed to preserve the same physical direction. The elbow bending direction and forearm unit direction are
\begin{equation}
\begin{aligned}
\mathbf{n}_t&=\cos\phi_t\,\mathbf{a}_t+\sin\phi_t\,\mathbf{b}_t,\\
\mathbf{v}_t&=-\cos\theta_t\,\mathbf{u}_t+\sin\theta_t\,\mathbf{n}_t.
\end{aligned}
\label{eq:forearm_direction}
\end{equation}
Here $\theta_t$ is the angle between the elbow-to-shoulder and elbow-to-hand directions, so $180^\circ$ denotes full extension. Elbow flexion expressed with full extension at zero is $180^\circ-\theta_t$. Trigonometric expressions use consistent angular units, with degree-valued parameters converted to radians for numerical evaluation.

The predicted coordinates are
\begin{equation}
\widehat{\mathbf{p}}_{E,t}=\mathbf{s}_t+L_{\mathrm{ua},t}\mathbf{u}_t,
\qquad
\widehat{\mathbf{p}}_{H,t}=\widehat{\mathbf{p}}_{E,t}+L_{\mathrm{fa},t}\mathbf{v}_t.
\label{eq:joint_forward_kinematics}
\end{equation}

The hand-position residual is

\begin{equation}
\widetilde{\mathbf{e}}_{t}
=
\widehat{\mathbf{p}}_{H,t}
-
\mathbf{p}_{H,t}.
\end{equation}
After subtracting the expected prediction-minus-observation offset $\mathbf{b}_{\mathrm{sys}}$,

\begin{equation}
\mathbf{e}_{t}
=
\widetilde{\mathbf{e}}_{t}
-
\mathbf{b}_{\mathrm{sys}}.
\end{equation}
The Mahalanobis distance is

\begin{equation}
d_{\mathrm{M},t}^{2}
=
\mathbf{e}_{t}^{\mathrm T}
\boldsymbol{\Sigma}_{t}^{-1}
\mathbf{e}_{t},
\end{equation}
where $\boldsymbol{\Sigma}_{t}$ denotes the covariance matrix of the spatial observation noise. The Gaussian observation term was expressed as

\begin{equation}
p(\mathbf{y}_{t}\mid\mathbf{z}_t)
=
\frac{1}{
(2\pi)^{3/2}
|\boldsymbol{\Sigma}_{t}|^{1/2}
}
\exp
\left(
-\frac{1}{2}d_{\mathrm{M},t}^{2}
\right).
\label{eq:observation_likelihood}
\end{equation}

\textbf{Configuration constraints.}
Anatomical bounds and regularization enter the posterior through the configuration factor
\begin{equation}
\psi(\mathbf{z}_t)=g_{\mathrm{geom},t}
\exp[-\lambda_\theta(\theta_t-90^\circ)^2]
\,\mathbb{I}(\mathbf{z}_t\in\mathcal{C}),
\label{eq:configuration_factor}
\end{equation}
where $\mathcal{C}$ contains the prescribed parameter bounds and $90^\circ$ is a reference internal elbow angle. Each segment-length discrepancy exceeding 0.01~m relative to the configured reference length contributes a factor of 0.5 to $g_{\mathrm{geom},t}$.

\textbf{Posterior inference.}
The maximum a posteriori (MAP) estimate is
\begin{equation}
\widehat{\mathbf{z}}_t
=\arg\max_{\mathbf{z}_t}
 p(\mathbf{z}_t\mid\mathbf{y}_t,\mathbf{h}_t,\mathcal{H}_t,H,G).
\label{eq:map_posterior_definition}
\end{equation}
Expanding the log posterior over the feasible set $\mathcal{C}$ gives
\begin{equation}
\begin{split}
\widehat{\mathbf{z}}_t=\arg\max_{\mathbf{z}_t\in\mathcal{C}}\bigl\{\\
&
\log p(\mathbf{y}_t\mid\mathbf{z}_t)
+\log p(\mathbf{s}_t\mid\mathbf{h}_t,H,G)\\
&+\log p(\mathbf{L}_t\mid H,G)
+\log p(\theta_t\mid\mathcal{H}_t)\\
&+\log p(\boldsymbol{\eta}_t\mid\mathcal{H}_t)
+\log g_{\mathrm{geom},t}\\
&\quad
-\lambda_{\theta}(\theta_t-90^\circ)^2\bigr\}.
\end{split}
\label{eq:map_estimation}
\end{equation}
Here $\lambda_{\theta}=0.001$ when the angle is expressed in degrees. The negative log posterior was minimized numerically using the limited-memory Broyden--Fletcher--Goldfarb--Shanno algorithm with bound constraints (L-BFGS-B) within the prescribed angle and segment-length bounds. Initialization used the nominal shoulder position, prescribed segment lengths and a geometrically feasible arm configuration, with the internal elbow angle obtained by the cosine rule. When a previous estimate was available, the initial angle combined 70\% of that estimate and 30\% of the geometric angle. Segment lengths were bounded within 95--105\% of their prescribed values; the angular bounds were $10^\circ$--$170^\circ$ for the right arm and $20^\circ$--$160^\circ$ for the left arm. The solver retained the best successful result across repeated starts and returned the initial parameter vector if all attempts failed. The inferred angle and directional histories were updated after each frame. The shoulder component of $\widehat{\mathbf{z}}_t$ and the elbow coordinate from Equation~\eqref{eq:joint_forward_kinematics} were combined with the observed head and hands for descriptor extraction.

\subsection{Construction of movement representations}\label{sec:movement_representation}

Following reconstruction, the descriptors introduced in Section~\ref{sec:biomechanical_indicators} are extracted from the reference and reconstructed trajectories and integrated into a movement representation that combines joint excursion, angular speed, equivalent muscle force and gravity utilization. 

For each movement sample, the four descriptor groups are standardized and concatenated into a single movement representation. Let

\begin{equation}
\mathbf{x}
=
\left[
\mathbf{x}_{\mathrm{ROM}}^{\mathsf T},
\mathbf{x}_{\mathrm{Vel}}^{\mathsf T},
\mathbf{x}_{\mathrm{Force}}^{\mathsf T},
\mathbf{x}_{\mathrm{Gravity}}^{\mathsf T}
\right]^{\mathrm T},
\end{equation}
where
$\mathbf{x}_{\mathrm{ROM}}\in\mathbb{R}^{8}$,
$\mathbf{x}_{\mathrm{Vel}}\in\mathbb{R}^{8}$,
$\mathbf{x}_{\mathrm{Force}}\in\mathbb{R}^{4}$,
and
$\mathbf{x}_{\mathrm{Gravity}}\in\mathbb{R}^{4}$
denote the four standardized descriptor groups extracted from bilateral upper limbs. The resulting vector
$\mathbf{x}\in\mathbb{R}^{24}$
is the movement representation used in the distance calculations below; the full representation is labeled All indicators in the figures. The four blocks also support domain-specific distance calculations.

For the public-data comparisons, each descriptor was standardized using the mean and standard deviation of its Baseline values. For descriptor $k$ in movement sample $i$ and condition $c$,
\begin{equation}
x_{i,k}^{(c)}=\frac{u_{i,k}^{(c)}-\mu_k^{\mathrm{ref}}}{\sigma_k^{\mathrm{ref}}},
\label{eq:descriptor_standardization}
\end{equation}
where $u_{i,k}^{(c)}$ is the unscaled descriptor, and $\mu_k^{\mathrm{ref}}$ and $\sigma_k^{\mathrm{ref}}$ are calculated across the reference movement samples using the population standard deviation. The same reference scaling parameters were applied to all three conditions. Descriptors with negligible reference variance were assigned a unit scaling factor. Standardized descriptors were concatenated without additional domain weighting. Because the four domains contain different numbers of descriptors, feature-wise standardization does not give the domains equal weight. Clinical standardization was performed separately from this public-data reference scaling, as described below.

Distances between these vectors quantify movement similarity in the selected representation, both for the full descriptor set and for each domain separately.

\subsection{Movement similarity and participant effects}\label{sec:movement_effects}

Two aspects of representation preservation were examined: movement similarity structure and variation between participants. Let $\mathbf{x}_{s,a}\in\mathbb{R}^{24}$ denote the standardized movement representation for action class $a$ performed by participant $s$. The distance between two movement samples $\mathbf{x}_{s_i,a_i}$ and $\mathbf{x}_{s_j,a_j}$ was calculated as

\begin{equation}
d_{ij}
=
\left\|
\mathbf{x}_{s_i,a_i}
-
\mathbf{x}_{s_j,a_j}
\right\|_{2},
\end{equation}
where smaller values indicate greater similarity between movement representations. Distances were calculated using the full representation and separately using the ROM, angular velocity, equivalent muscle force and gravity utilization descriptors. Each eligible unordered sample pair was included once ($i<j$). Self-pairs, symmetric duplicates and pairs belonging to the same action class were excluded. Participant relationships were therefore compared among movements from different action classes.

To define relationships among action classes, a reference prototype was calculated by averaging the Baseline movement representations for each class across participants:

\begin{equation}
\boldsymbol{\mu}_{a}
=
\frac{1}{N_a}
\sum_{s=1}^{N_a}
\mathbf{x}_{s,a},
\end{equation}
where $N_a$ denotes the number of participants performing action class $a$. The distance between reference prototypes for classes $a$ and $b$ was defined as

\begin{equation}
D_{ab}
=
\left\|
\boldsymbol{\mu}_{a}
-
\boldsymbol{\mu}_{b}
\right\|_{2}.
\end{equation}

The distribution of $D_{ab}$ defined three reference similarity categories: \emph{Similar} for the lowest third, \emph{Intermediate} for the middle third and \emph{Different} for the highest third. These categories summarize relationships derived from the Baseline movement representations and provide the reference structure for subsequent comparisons. Thus, $D_{ab}$ describes action classes through their reference prototypes, whereas $d_{ij}$ describes individual movement samples. The sample distances were used to estimate the functional gradient effect (FGE) and person effect (PE).

The FGE summarizes changes in sample distances across the three reference similarity categories and addresses preservation of movement similarity structure. The PE summarizes differences between distances for samples from the same participant and those from different participants and addresses preservation of participant variation. The analysis was organized at two levels. Global FGE and PE summaries were obtained for five descriptor sets: the full representation, ROM, angular velocity, equivalent muscle force and gravity utilization. Within each descriptor set, PE was additionally examined for Similar, Intermediate and Different pairs separately. This separates variation across similarity categories from variation associated with participant identity.
Global coefficients were estimated separately for each condition and descriptor set using an additive ordinary least-squares model,
\begin{equation}
d_{ij}=\beta_0+\beta_{\mathrm{FGE}}q_{ij}+\beta_{\mathrm{PE}}r_{ij}+\varepsilon_{ij},
\label{eq:pairwise_effect_model}
\end{equation}
where $q_{ij}=0,1,2$ codes Similar, Intermediate and Different pairs, respectively, and $r_{ij}=0$ for two samples from the same participant and $r_{ij}=1$ for samples from different participants. Thus, $\beta_{\mathrm{FGE}}$ is the fitted distance increment per category step, adjusted for participant relationship, and $\beta_{\mathrm{PE}}$ is the fitted difference between different-participant and same-participant distances, adjusted for similarity category. A positive PE coefficient indicates larger distances between participants. FGE summarizes the fitted linear trend across the three ordered similarity categories.

\subsection{Evaluation strategy}\label{sec:evaluation}

Evaluation examined geometric agreement and preservation of movement representations in the public dataset, followed by clinical associations in the VR cohort. Both reconstruction conditions were evaluated using the same reference trajectories and descriptor extraction procedure.

\textbf{Geometric evaluation.}
Reconstructed shoulder and elbow positions were compared with the reference joint positions. Three-dimensional Euclidean errors were summarized alongside absolute errors for each coordinate axis. The plotted Euclidean-error intervals were normalized by reference shoulder width for shoulder joints and by ipsilateral upper-arm length for elbow joints. The reported axis-wise method comparisons used one-sided paired $t$-tests.

\textbf{Movement representation preservation.}
The Baseline, Geometry-only and Bayesian representations were compared using pairwise distance patterns and FGE and PE coefficients. Analyses covered the full representation, the four descriptor domains and PE within each reference similarity category. Coefficient deviations were calculated as the reconstructed-condition coefficient minus the corresponding Baseline coefficient. These signed deviations describe the direction of change, with zero indicating matching coefficients.

Coefficient uncertainty was summarized using participant-level bootstrap resampling. In each replicate, participants were sampled with replacement, retaining all movement samples from each selected participant, including repeated selections. Eligible sample pairs were reconstructed using the rules in Section~\ref{sec:movement_effects}, and the regression coefficients were refitted with the reference action-pair categories held fixed. The global coefficient-deviation summaries in Table~\ref{tab:baseline_deviation} were based on 500 bootstrap coefficient records per condition. Reported means and standard deviations summarize these coefficient-deviation distributions, obtained by resampling the 40 participants.

The reported paired $t$-tests compared the 500 paired bootstrap coefficient-deviation records between reconstruction conditions.

\textbf{Clinical association analysis.}
Patients were stratified using the median FMA score, an FMA threshold of 50 for severity, and median age in the respective analyzed cohorts \cite{ierardi2026defining}. The median-based and threshold-based FMA stratifications were alternative groupings of the same clinical measure.
Clinical analyses used feature-wise standardized movement representations calculated from the available patient data, independently of the public-data scaling parameters. For each reconstruction condition, the separation score for patient $i$ was defined as
\begin{equation}
S_i =
\left\|\mathbf{z}_i-\mathbf{c}_{\mathrm{other},i}\right\|_2
-
\left\|\mathbf{z}_i-\mathbf{c}_{\mathrm{own},-i}\right\|_2,
\label{eq:clinical_separation}
\end{equation}
where $\mathbf{z}_i\in\mathbb{R}^{m}$ is the standardized patient movement representation in the selected $m$-dimensional feature set, $\mathbf{c}_{\mathrm{other},i}$ is the mean representation of patients in the opposite group, and $\mathbf{c}_{\mathrm{own},-i}$ is the mean representation of the patient's own group after excluding patient $i$. More explicitly, for group membership $g_i\in\{0,1\}$, the centroids are
\begin{equation}
\mathbf{c}_{\mathrm{own},-i}
=\frac{\sum_{j\ne i:g_j=g_i}\mathbf{z}_j}{n_{g_i}-1},
\qquad
\mathbf{c}_{\mathrm{other},i}
=\frac{\sum_{j:g_j\ne g_i}\mathbf{z}_j}{n_{1-g_i}},
\label{eq:clinical_centroids}
\end{equation}
where $n_g$ denotes the number of analyzed patients in group $g$. Thus, only the own-group centroid excludes patient $i$; the opposite-group centroid uses all patients in that group. The two distances are computed in the same descriptor space for a given analysis. Positive scores indicate greater proximity to the patient's assigned group. Scores were examined for the full representation, individual descriptor domains and angular descriptors. Reported within-condition comparisons against zero used two-sided one-sample $t$-tests on patient-level scores. Descriptive clinical error bars were calculated as $\mathrm{SD}(S_i)/\sqrt{n}$, where $n$ is the number of analyzed patients in the corresponding stratification.
FMA and severity stratifications examined impairment associations, while age provided an exploratory demographic comparison.

\section{Results}\label{sec5}

\subsection{Structure of the reference movement representation}\label{sec5.1}

\begin{figure*}[!t]
    \centering
    \includegraphics[width=0.72\textwidth,height=0.68\textheight,keepaspectratio]{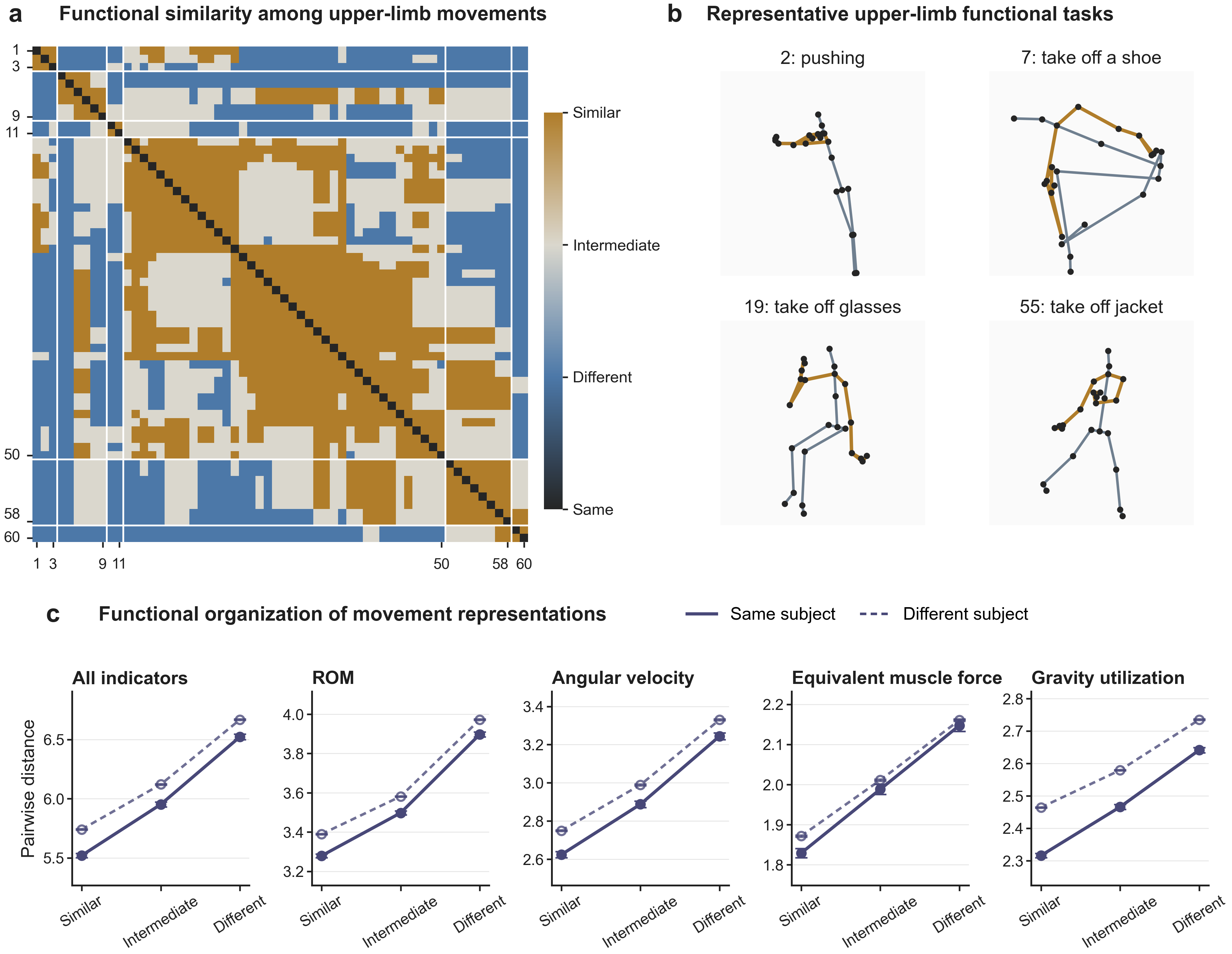}
    \caption{
    \textbf{Structure of the reference movement representation.}
    \textbf{a}, Similarity matrix defined by reference action-prototype distances.
    \textbf{b}, Representative human actions from which upper-limb trajectories were extracted.
    \textbf{c}, Distances within the reference movement representation. Mean pairwise distances are shown across Similar, Intermediate and Different movement pairs for same-participant and different-participant comparisons. Points indicate means and error bars indicate standard errors of the mean.
    }
    \label{fig:functional_encoding}
\end{figure*}

The Baseline movement representation was derived from the standardized 24 descriptors extracted from the complete reference trajectories. Reference prototype distances defined the action-class similarity matrix, with representative actions illustrating the movement tasks in the dataset (Figure~\ref{fig:functional_encoding}a,b).

Mean pairwise distances increased from \textit{Similar} through \textit{Intermediate} to \textit{Different} pairs for the full representation and all four descriptor domains (Figure~\ref{fig:functional_encoding}c). These gradients characterized the reference similarity structure summarized by FGE.

Distances between movements from different participants were larger than those between movements from the same participant across the reference similarity categories. The approximately parallel curves indicated a consistent participant-associated distance difference, summarized by PE. FGE and PE provided complementary reference summaries for assessing changes after reconstruction.

\subsection{Reference-representation changes under geometry-only reconstruction}\label{sec5.2}

The Geometry-only representation was compared with the Baseline to examine changes in movement similarity structure and participant-associated variation after reconstructing the unobserved shoulders and elbows from sparse head and hand observations.

\begin{figure*}[!t]
    \centering
    \includegraphics[width=0.72\textwidth,height=0.68\textheight,keepaspectratio]{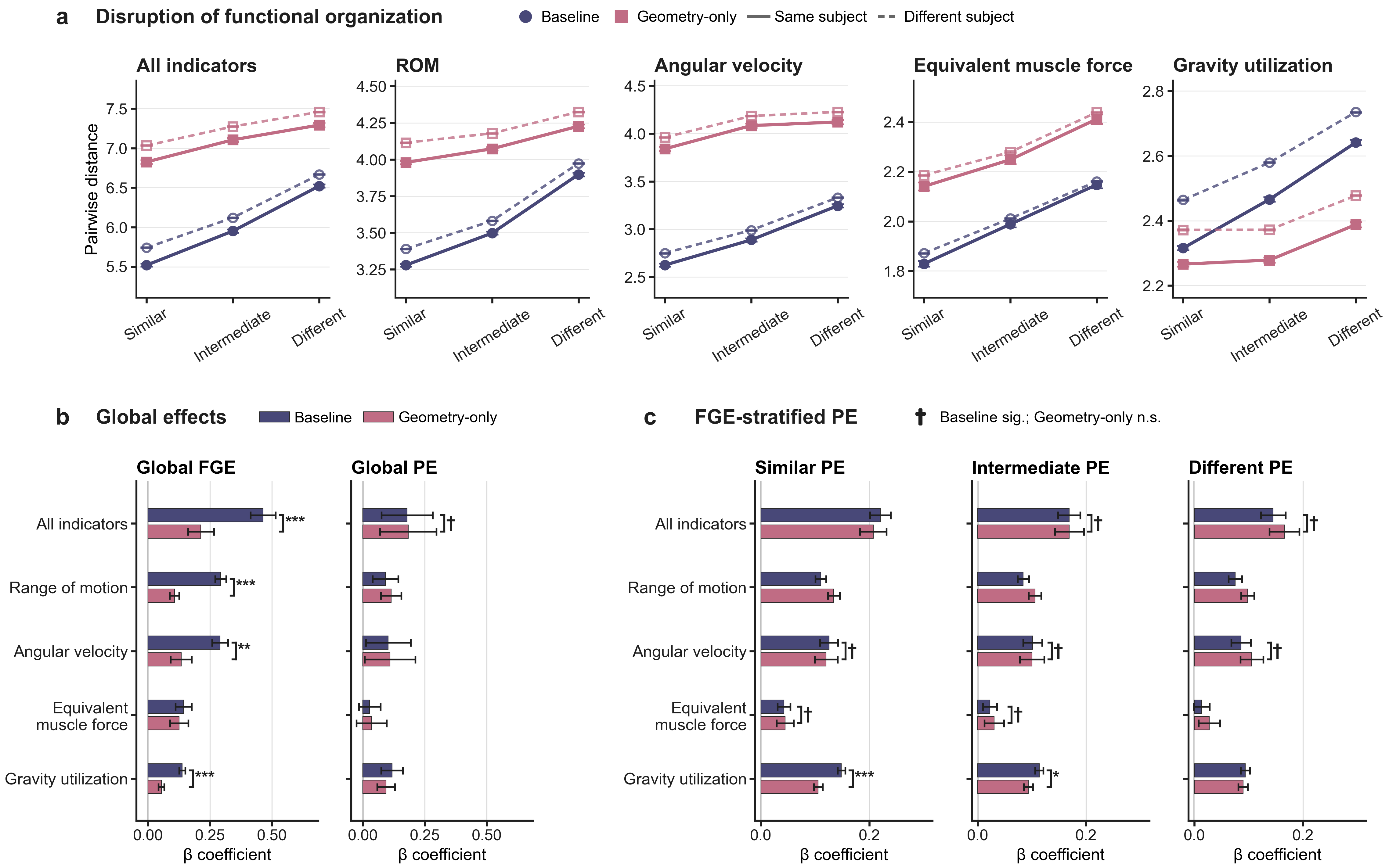}
    \caption{
    \textbf{Reference-representation changes under geometry-only reconstruction.}
    \textbf{a}, Pairwise distance patterns for the Baseline and Geometry-only movement representations.
    \textbf{b}, Global functional gradient effect (FGE) and person effect (PE) coefficients for the full representation and four descriptor domains.
    \textbf{c}, PE coefficients estimated within Similar, Intermediate and Different reference similarity categories.
    Bars show $\beta$ coefficients as mean $\pm$ standard deviation. Asterisks indicate that the Geometry-only coefficient was significantly lower than the corresponding Baseline estimate ($^{*}P<0.05$, $^{**}P<0.01$, $^{***}P<0.001$). Daggers indicate Baseline effects that were significantly positive but were no longer significant after Geometry-only reconstruction.
    }
    \label{fig:geometry_only_functional_organization}
\end{figure*}

Geometry-only reconstruction broadly retained the ordering of mean distances across the reference similarity categories, but compressed the category gradients for the full representation, ROM, angular velocity and gravity utilization (Figure~\ref{fig:geometry_only_functional_organization}a). Absolute distance levels also changed: distances were generally higher for the full representation, ROM, angular velocity and equivalent muscle force, whereas the gravity utilization pattern differed across categories.

Global FGE coefficients were lower than the Baseline for the full representation, ROM, angular velocity and gravity utilization, while equivalent muscle force showed a smaller change (Figure~\ref{fig:geometry_only_functional_organization}b). Global PE followed a different pattern, with numerical increases for ROM and decreases for gravity utilization. Thus, changes in category gradients and participant-associated differences were not uniform across descriptor domains.

Similarity-stratified PE further revealed differences between domains and categories (Figure~\ref{fig:geometry_only_functional_organization}c). Gravity utilization coefficients were significantly lower than the Baseline for Similar and Intermediate pairs. Several other coefficients retained comparable mean values while no longer meeting the within-condition significance criterion, as indicated by daggers. The following analyses examined localization errors and the corresponding movement representations under Bayesian reconstruction.

\subsection{Joint-localization errors under Bayesian reconstruction}\label{sec5.3}

\begin{figure*}[!t]
    \centering
    \includegraphics[width=0.72\textwidth,height=0.68\textheight,keepaspectratio]{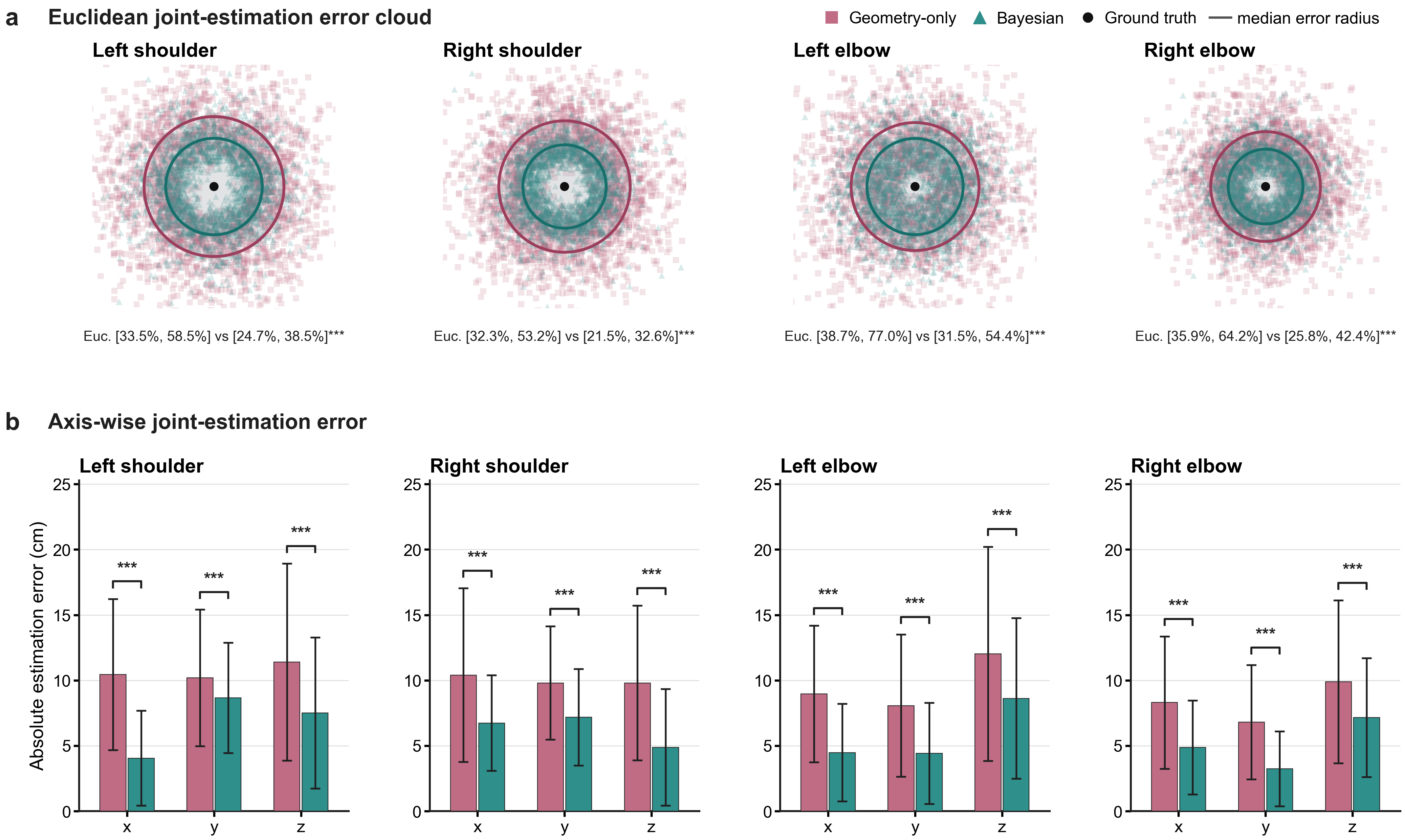}
    \caption{
    \textbf{Joint-localization errors under geometry-only and Bayesian reconstruction.}
    \textbf{a}, Radial distributions of three-dimensional Euclidean estimation errors for the shoulder and elbow joints under the Geometry-only and Bayesian conditions. Paired $[Q_1,Q_3]$ intervals are ordered as Geometry-only followed by Bayesian and are expressed as percentages of the corresponding reference anatomical scale: shoulder width for shoulder joints and ipsilateral upper-arm length for elbow joints.
    \textbf{b}, Mean absolute errors along the $x$, $y$ and $z$ axes. Bars indicate means and error bars indicate standard deviations. Asterisks indicate one-sided paired $t$-tests between the Geometry-only and Bayesian conditions ($^{*}P<0.05$, $^{**}P<0.01$, $^{***}P<0.001$).
    }
    \label{fig:joint_estimation_error}
\end{figure*}

Shoulder and elbow localization errors were compared between Geometry-only and Bayesian reconstruction using the public-data reference skeleton (Figure~\ref{fig:joint_estimation_error}).

Mean three-dimensional errors for the left and right elbows decreased from 19.5 and 16.8~cm under Geometry-only reconstruction to 14.3 and 11.5~cm under Bayesian reconstruction, respectively. Bayesian reconstruction also produced more concentrated error distributions and smaller plotted interquartile error intervals for the bilateral shoulders and elbows (Figure~\ref{fig:joint_estimation_error}a). The figure also expresses these intervals relative to reference shoulder width or ipsilateral upper-arm length, providing anatomical scale for the coordinate errors.

Mean absolute errors along the coordinate axes were lower under Bayesian reconstruction (Figure~\ref{fig:joint_estimation_error}b). We next examined whether the reconstructed trajectories also retained the reference movement similarity structure and participant-associated variation.

\subsection{Reference-representation comparison under Bayesian reconstruction}\label{sec5.4}

The Bayesian movement representation was compared with the Baseline using distance patterns, global FGE and PE coefficients, and similarity-stratified PE. Signed coefficient deviations for both reconstruction methods are reported in Table~\ref{tab:baseline_deviation}.

\begin{figure*}[!t]
    \centering
    \includegraphics[width=0.72\textwidth,height=0.68\textheight,keepaspectratio]{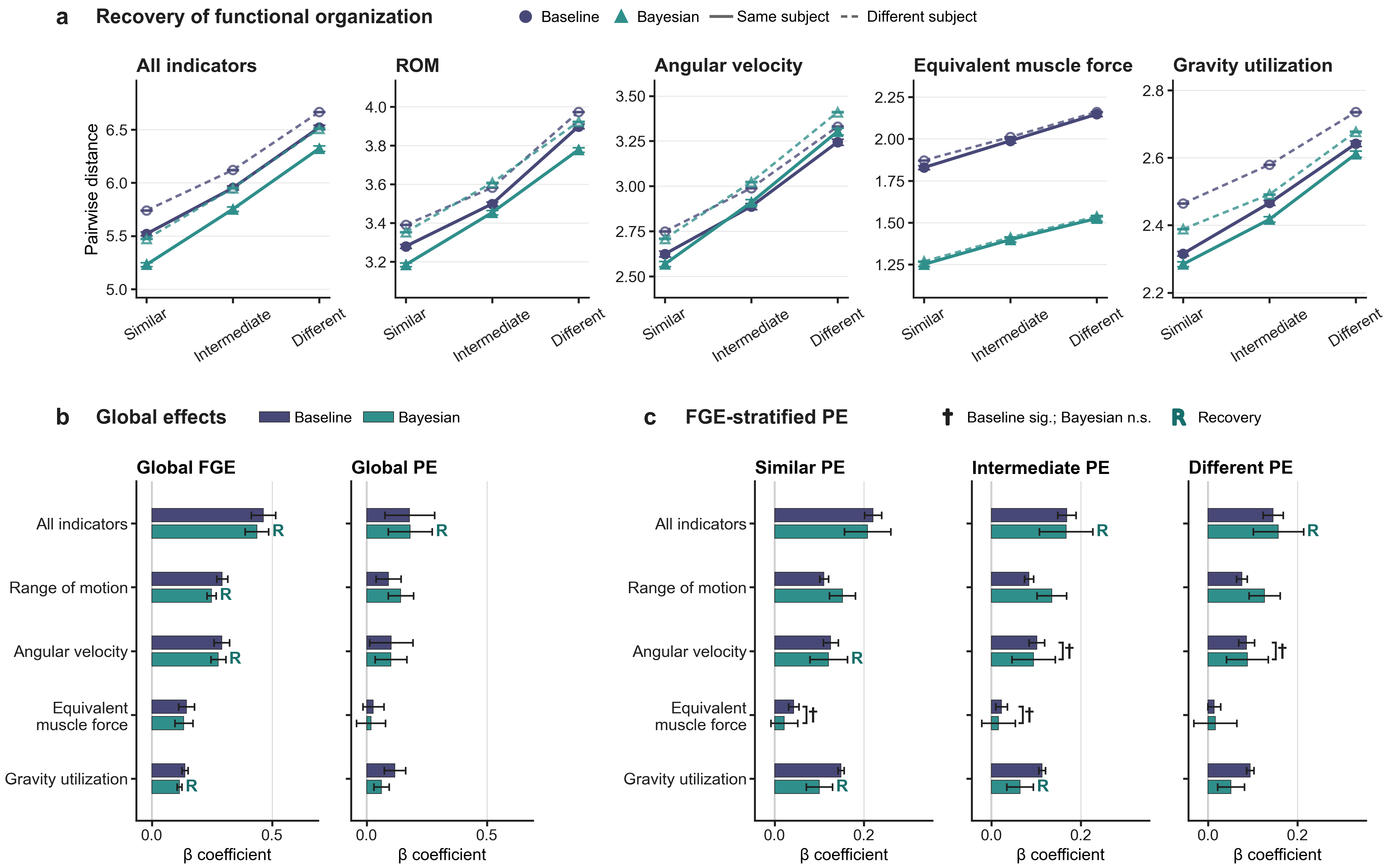}
    \caption{
    \textbf{Reference-representation comparison under Bayesian reconstruction.}
    \textbf{a}, Pairwise distance patterns for the Baseline and Bayesian movement representations.
    \textbf{b}, Global FGE and PE coefficients estimated for the full representation and four descriptor domains.
    \textbf{c}, PE coefficients estimated within Similar, Intermediate and Different reference similarity categories.
    Daggers indicate effects that were significant in the Baseline but not in the Bayesian condition. \textbf{R} denotes descriptive recovery of the reference coefficient pattern relative to Geometry-only reconstruction.
    }
    \label{fig:bayesian_functional_organization}
\end{figure*}

\begin{table*}[!t]
\centering
\caption{
\textbf{Signed coefficient deviations from the Baseline.}
Mean coefficient deviations ($\Delta\beta$) across 500 bootstrap records are reported in units of $\times10^{-2}$, with bootstrap standard deviations shown in parentheses. Negative values indicate coefficients smaller than the Baseline. Reported statistical comparisons between the Geometry-only and Bayesian representations used paired $t$-tests on signed deviations. These tests do not directly compare absolute deviations or establish equivalence to the Baseline.
}
\label{tab:baseline_deviation}
\small
\setlength{\tabcolsep}{3.5pt}
\begin{tabular}{lp{0.22\linewidth}rrrr}
\toprule
\multicolumn{1}{l}{\textbf{Effect}} &
\multicolumn{1}{l}{\textbf{Indicator}} &
\multicolumn{1}{c}{\textbf{Geometry-only}} &
\multicolumn{1}{c}{\textbf{Bayesian}} &
\multicolumn{1}{c}{\textbf{$t$}} &
\multicolumn{1}{c}{\textbf{$P$}} \\
\midrule

\multirow{5}{*}{\shortstack[l]{Global\\FGE}}
& All indicators
& $-25.0$ (4.1)
& $-2.7$ (3.6)
& $-126.23$
& $<0.001$ \\

& Range of motion
& $-18.6$ (2.3)
& $-4.5$ (2.0)
& $-136.83$
& $<0.001$ \\

& Angular velocity
& $-15.7$ (3.9)
& $-1.4$ (3.6)
& $-79.00$
& $<0.001$ \\

& Equivalent muscle force
& $-1.8$ (1.6)
& $-1.0$ (1.3)
& $-14.65$
& $<0.001$ \\

& Gravity utilization
& $-8.4$ (1.1)
& $-2.3$ (0.8)
& $-166.91$
& $<0.001$ \\

\midrule

\multirow{5}{*}{\shortstack[l]{Global\\PE}}
& All indicators
& $1.0$ (8.0)
& $0.3$ (6.2)
& $2.16$
& $0.031$ \\

& Range of motion
& $2.3$ (3.2)
& $5.1$ (3.9)
& $-15.95$
& $<0.001$ \\

& Angular velocity
& $0.7$ (7.7)
& $-0.2$ (5.5)
& $2.34$
& $0.019$ \\

& Equivalent muscle force
& $0.8$ (3.4)
& $-1.0$ (3.5)
& $23.98$
& $<0.001$ \\

& Gravity utilization
& $-2.4$ (2.6)
& $-5.6$ (2.2)
& $43.90$
& $<0.001$ \\

\bottomrule
\end{tabular}
\end{table*}

Bayesian reconstruction retained the ordered distance pattern across Similar, Intermediate and Different pairs (Figure~\ref{fig:bayesian_functional_organization}a). The category gradients more closely followed the reference pattern in several domains, although distance levels remained displaced in some cases. In particular, equivalent muscle force distances were lower than the Baseline despite similar category gradients. FGE agreement reflects preservation of the category gradient.

Mean signed FGE deviations were closer to zero under Bayesian reconstruction for the full representation and all four descriptor domains (Table~\ref{tab:baseline_deviation}). For the full representation, the mean deviation changed from $-25.0\times10^{-2}$ under Geometry-only reconstruction to $-2.7\times10^{-2}$ under Bayesian reconstruction. ROM, angular velocity, equivalent muscle force and gravity utilization showed the same direction of change toward the reference gradient.

Global PE preservation varied across domains. Mean signed deviations were closer to zero for the full representation ($1.0$ to $0.3$) and angular velocity ($0.7$ to $-0.2$), but farther from zero for ROM ($2.3$ to $5.1$), equivalent muscle force ($0.8$ to $-1.0$) and gravity utilization ($-2.4$ to $-5.6$), all in units of $\times10^{-2}$. These values describe the proximity of the mean signed deviation to zero; the paired tests in the table compare signed deviations between methods.

Similarity-stratified PE showed that these domain differences also depended on the reference category (Figure~\ref{fig:bayesian_functional_organization}c). For the full representation, mean Bayesian coefficients remained near the Baseline across the three categories, whereas ROM coefficients were numerically higher throughout. Angular velocity coefficients were near the reference for Similar pairs but lower for Intermediate and Different pairs; the latter two effects did not meet the within-condition significance criterion. Gravity utilization coefficients remained below the Baseline in all three categories. Together, the global and stratified summaries showed more consistent reference-gradient preservation than preservation of participant-associated differences.

\subsection{Exploratory associations with clinical stratification}
\label{sec5.5}

The clinical analyses included 35 patients with complete VR recordings: 33 contributed to FMA-median and FMA-threshold stratifications, and 35 to age stratification. Separation scores were calculated as described in Section~\ref{sec:evaluation}. Table~\ref{tab:patient_characteristics} describes the 45 recruited patients.

\begin{table}[!htbp]
\caption{
\textbf{Characteristics of the recruited clinical cohort.}
Continuous variables are presented as mean $\pm$ standard deviation (SD), and categorical variables as patient counts. FMA denotes the Fugl--Meyer Assessment. The table describes the 45 recruited patients.
}
\label{tab:patient_characteristics}
\centering
\begin{minipage}{\linewidth}
\centering
\small
\renewcommand{\arraystretch}{1.2}
\setlength{\tabcolsep}{10pt}
\begin{tabular}{@{}lc@{}}
\toprule
\textbf{Characteristic} & \textbf{Value} \\
\midrule
Number of patients & 45 \\
Age (years) & $61.8 \pm 15.5$ \\
Sex & Male, 34; female, 11 \\
Affected side & Left, 22; right, 23 \\
FMA score ($n=43$) & $42.2 \pm 18.0$ \\
\bottomrule
\end{tabular}
\end{minipage}
\end{table}

\begin{figure*}[!t]
    \centering
    \includegraphics[width=0.90\linewidth,height=0.72\textheight,keepaspectratio]{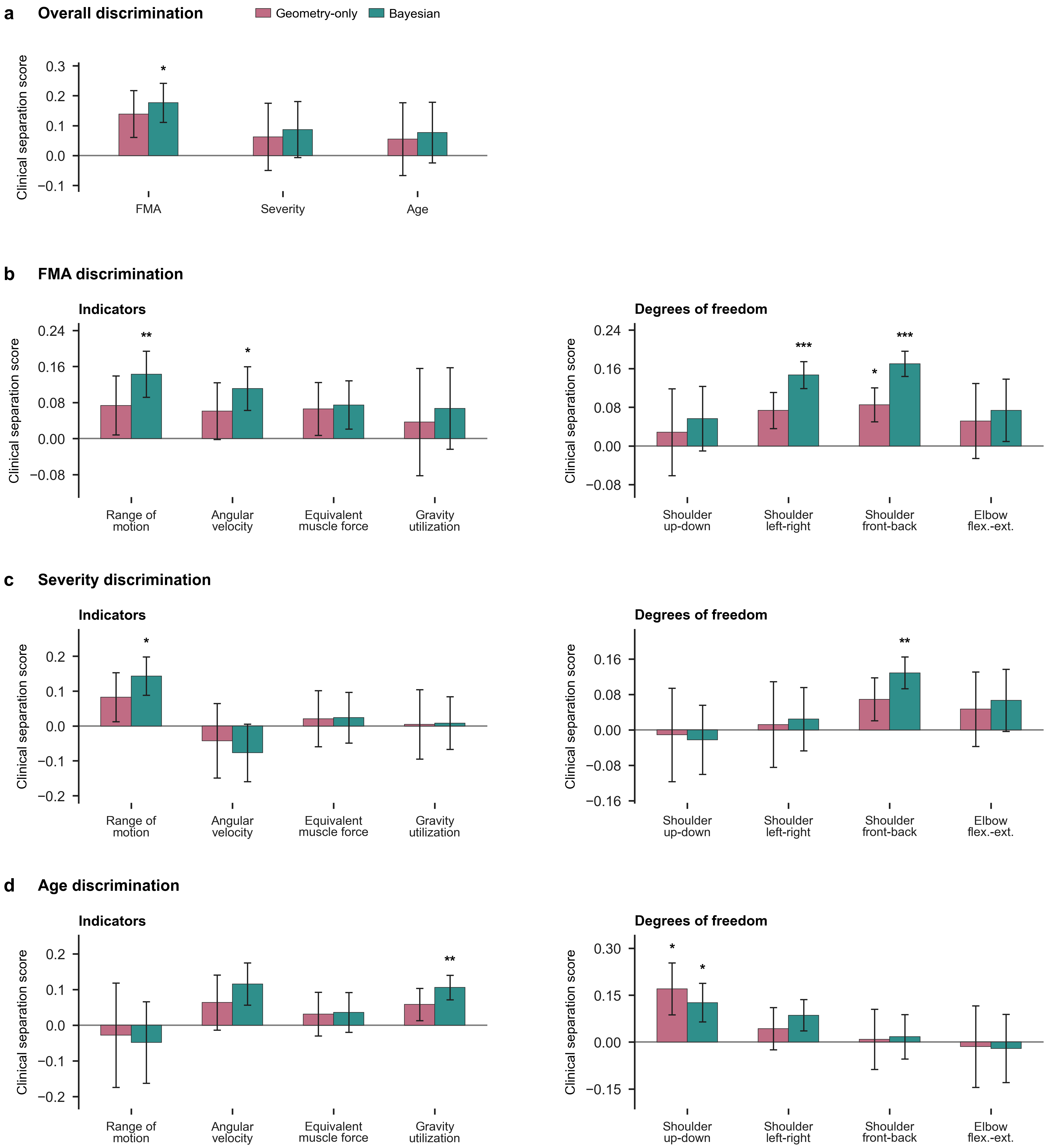}
    \caption{
    \textbf{Exploratory associations with clinical stratification.}
    \textbf{a}, Overall clinical separation scores under FMA-median ($n=33$), FMA-threshold ($n=33$) and age-based ($n=35$) patient stratifications. The FMA-threshold analysis is labeled Severity in the figure.
    \textbf{b--d}, Clinical separation scores calculated for descriptor domains (left) and angular-descriptor feature sets (right) for FMA-median, FMA-threshold and age stratifications, respectively.
    Bars represent mean $\pm$ s.e.m. Asterisks denote the reported within-condition comparisons against zero, assessed using two-sided one-sample $t$-tests; they do not indicate between-method differences ($^{*}P<0.05$, $^{**}P<0.01$, $^{***}P<0.001$).
    }
    \label{fig:clinical_validity}
\end{figure*}

Overall mean separation scores were positive under both reconstruction methods for all three stratifications and numerically higher under Bayesian reconstruction (Figure~\ref{fig:clinical_validity}a). Only the Bayesian score for FMA-median stratification was significantly different from zero; neither method reached significance at the overall level for FMA-threshold or age stratification.

For FMA-median stratification, Bayesian scores were significantly positive for ROM and angular velocity, and for shoulder horizontal motion and shoulder flexion-extension descriptors (Figure~\ref{fig:clinical_validity}b). Shoulder flexion-extension also showed significant positive separation under Geometry-only reconstruction.

For FMA-threshold stratification, significant positive separation under Bayesian reconstruction was observed for ROM and shoulder flexion-extension (Figure~\ref{fig:clinical_validity}c). In the age analysis, gravity utilization showed significant positive separation under Bayesian reconstruction, while shoulder elevation showed significant positive separation under both methods (Figure~\ref{fig:clinical_validity}d). These findings localized the exploratory clinical associations to specific descriptor domains and shoulder motions.

\section{Discussion}

The main contribution of this study is an evaluation framework that distinguishes preservation of movement similarity from preservation of participant-associated variation after sparse reconstruction. Bayesian reconstruction showed lower localization errors and mean FGE deviations closer to the Baseline across all descriptor domains, whereas PE preservation varied by domain and similarity category. Exploratory clinical associations linked selected representations to FMA-based stratification. The two aspects of representation preservation therefore provide different information about reconstructed motion.

Movement-quality assessment considers trajectory, coordination and compensation measures \cite{Kwakkel2019,Schwarz2019,Jackson2023}. Agreement at the level of the intended measures is also important when comparing acquisition systems, as illustrated by the comparison of inertial and optical measurements in stroke by Unger et al. \cite{Unger2024MovementQuality}. Here, FGE and PE extend coordinate-level evaluation to relationships among descriptor vectors. Equivalent muscle force illustrates their distinct roles: distance levels remained displaced even when category gradients were similar. 

The differing FGE and PE patterns indicate that retaining action-category relationships does not ensure equal retention of participant-associated differences. Body dimensions, movement execution and descriptor sensitivity are possible contributors, although their effects were not separated. PE represents participant-associated variation within the selected descriptor space. Evaluating it separately from FGE helps identify which aspects of that space are retained for a downstream task.

Head-derived shoulder-position priors, anthropometric information and recent motion history jointly constrain unobserved shoulder positions and arm configurations. The elbow angle enters the hand-position likelihood through the two-segment forward kinematic model. Pose estimation remains challenging under ambiguous and incomplete observations \cite{Zheng2023HPE}. Recent approaches to sparse VR-based human motion estimation address this ambiguity through body shape estimation in HMD-Poser \cite{Dai2024HMDPoser}, environmental context and uncertainty modeling in EnvPoser \cite{Xia2025EnvPoser}, and hierarchical modeling of joint orientation uncertainty in FisherPoser \cite{Xia2026FisherPoser}. The present framework examines how reconstruction affects the movement similarity structure and participant-associated variation encoded by downstream biomechanical descriptors. In stroke, useful constraints must accommodate atypical movement rather than suppress clinically informative variation. The independent contributions of shoulder-position inference, length priors and temporal regularization remain to be established through component analyses.

The clinical findings identify descriptor sets for further assessment. Under FMA-median stratification, the Bayesian representation showed positive separation for ROM, angular velocity and selected shoulder motions. FMA characterizes motor impairment \cite{FuglMeyer1975,Winstein2016}, while movement measures may relate differently to impairment and activity capacity, as demonstrated by Alt Murphy et al. \cite{AltMurphy2012Kinematics}. The domain-specific associations here support examining individual descriptor sets alongside the full representation. FMA-threshold stratification uses the same clinical measure; age addresses a demographic association.

Measurement and modeling limitations remain. Kinect-derived reference skeletons and simulated sparse observations differ from clinical VR acquisition, and the action set extends beyond rehabilitation-specific tasks. Proximal reference errors and segment uncertainty propagate into coordinates and derivatives. Equivalent muscle force characterizes modeled segment loading, while gravity utilization describes the balance of the defined power terms. Their physiological interpretation requires comparison with independent mechanical measurements. Patient reference trajectories were unavailable to establish the accuracy of reconstructed pathological motion.

Similarity categories were derived from the reference representation, so the analysis evaluates retention of that structure. Domains also differ in dimensionality. Shared samples in pairwise distances and shared centroids in clinical scores require appropriate handling of dependence. Exploratory feature comparisons raise multiplicity concerns. Clinical analyses involved 33--35 of 45 recruited patients; the characteristics of these analysis subsets require separate description.

Further validation should establish patient joint trajectories and descriptor values against synchronized reference measurements, and propagate reconstruction uncertainty into the representations. Independent tasks and participants would strengthen evaluation of reference retention; longitudinal studies could then examine reliability and sensitivity to recovery. This would establish how the framework can contribute to rehabilitation assessment.

\section{Conclusions}

This study presents an interpretable framework for evaluating how sparse upper limb reconstruction preserves movement representations beyond joint localization accuracy. Bayesian reconstruction yielded lower shoulder and elbow localization errors and mean FGE deviations closer to the reference across the full representation and all four descriptor domains, whereas PE preservation varied across domains and similarity categories. Exploratory clinical analyses identified associations between selected movement representations and FMA-based stratification. These findings support evaluating movement similarity structure and participant-associated variation separately when assessing sparse reconstruction for rehabilitation applications. Validation against patient reference measurements is needed to assess clinical applicability.

\section*{Supplementary Information}
Online Resource~1 contain Note~1: NTU RGB+D human-action classes; Table~S1: Official action classes of the NTU RGB+D dataset; Note~2: Supplementary statistical models for movement descriptors; Table~S2: Action-group definitions and sample composition; and Table~S3: Comparison of descriptor-level statistical models using the Akaike information criterion.

\FloatBarrier
\appendices
\numberwithin{equation}{section}
\renewcommand{\theequation}{\thesection\arabic{equation}}
\renewcommand{\theHequation}{appendix.\thesection.\arabic{equation}}
\section{Clinical VR assessment protocol}
\label{sec:appendix_dataset}
\label{sec:appendix_clinical_dataset}

\begin{figure*}[!t]
    \centering
    \includegraphics[width=0.72\textwidth,height=0.68\textheight,keepaspectratio]{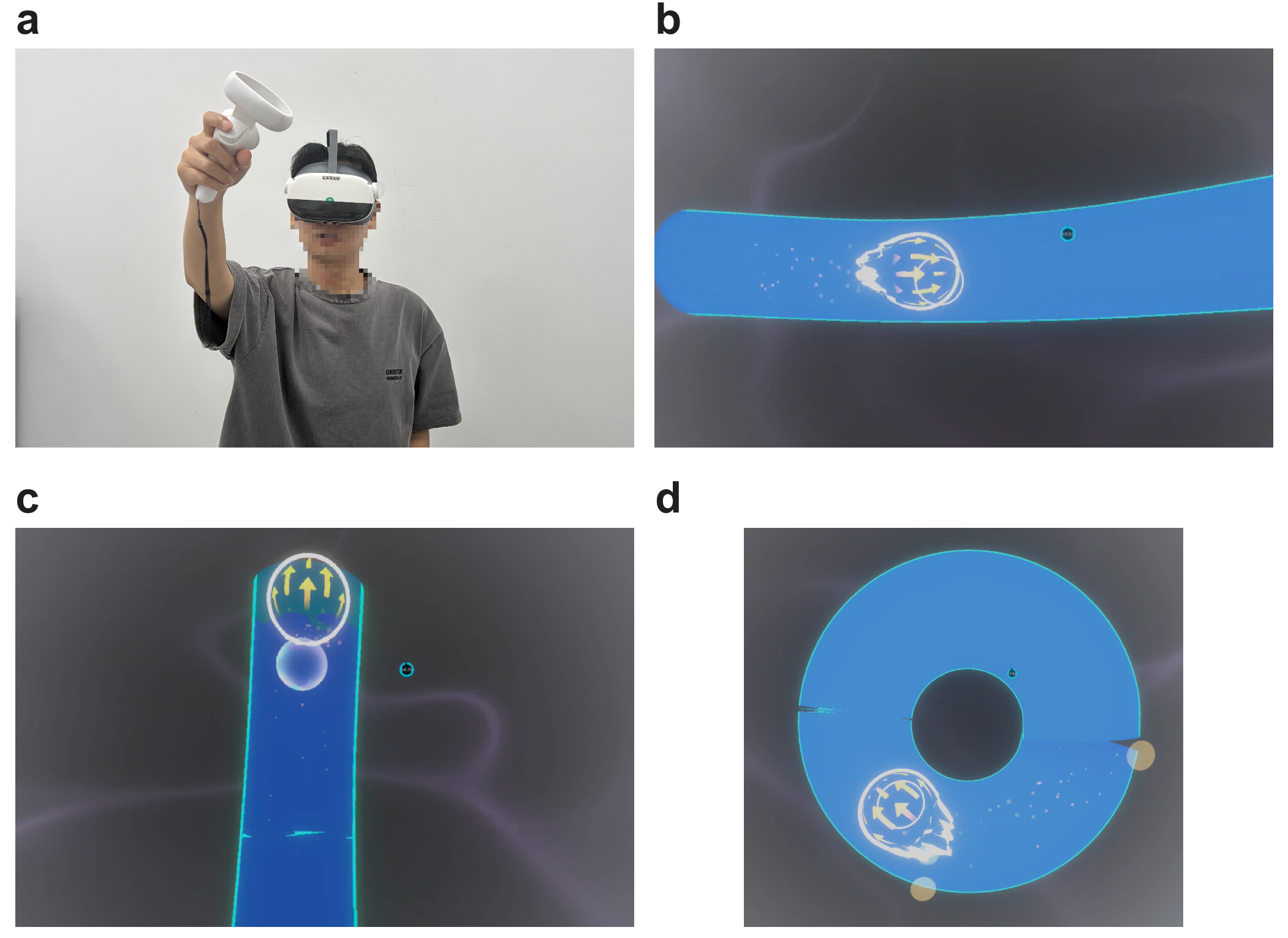}
    \caption{
    \textbf{Standardized VR-based upper-limb assessment protocol.}
    \textbf{a}, Experimental setup for clinical data acquisition.
    \textbf{b}, Horizontal trajectory-tracking task.
    \textbf{c}, Vertical trajectory-tracking task.
    \textbf{d}, Circular trajectory-tracking task.
    }
    \label{fig:vr_protocol}
\end{figure*}

The clinical assessment protocol consisted of three standardized trajectory-tracking tasks designed to evaluate upper-limb movement under representative movement directions (Figure~\ref{fig:vr_protocol}): \textit{horizontal, vertical and circular trajectory tracking}.

For the horizontal and vertical tracking tasks, participants followed the displayed trajectory in one direction and then returned along the same path. For the circular tracking task, participants completed one clockwise and one counter-clockwise cycle. These directions defined six movement conditions within a single assessment session.

During each task, the VR system synchronously recorded the three-dimensional positions $(x,y,z)$ and quaternion orientations $(q_x,q_y,q_z,q_w)$ of the head and both hands. Each recording therefore comprised temporally ordered position and orientation observations at three tracked locations. These recordings supplied the sparse motion sequences used before descriptor extraction.

\section{Mathematical definitions of movement descriptors}\label{secA}

The four descriptor domains were calculated separately for each arm. ROM and angular velocity summarize the four angular trajectories, while equivalent muscle force and gravity utilization summarize the upper arm and forearm. The latter two are model-defined mechanical descriptors.

\subsection{Range of motion}

ROM quantifies task-specific angular excursion.
For the $j$-th degree of freedom, the ROM is defined as

\begin{equation}
\mathrm{ROM}_{j}
=
\max_{t}\theta_j(t)
-
\min_{t}\theta_j(t),
\label{eq:appendix_definition_1}
\end{equation}
where $\theta_j(t)$ denotes the joint angle at time $t$. ROM is expressed in degrees ($^\circ$).

\subsection{Angular velocity}

Angular velocity characterizes the dynamic speed of joint movement.
The instantaneous angular velocity is obtained from the temporal derivative of the joint angle,

\begin{equation}
\omega_j(t)
=
\frac{d\theta_j(t)}{dt},
\label{eq:appendix_definition_2}
\end{equation}
where $\theta_j(t)$ represents the angular trajectory of the $j$-th degree of freedom.
To summarize the movement speed over an entire task while avoiding cancellation between opposite movement directions, the mean absolute angular velocity is calculated as

\begin{equation}
\bar{\omega}_j
=
\frac{1}{K}
\sum_{k=1}^{K}
\left|
\omega_j(t_k)
\right|,
\label{eq:appendix_definition_3}
\end{equation}
where $K$ denotes the number of sampled frames. Angular velocity is expressed in degrees per second. The mean absolute value summarizes speed without cancellation between movement directions.

\subsection{Equivalent muscle force}

Equivalent muscle force characterizes modeled segment loading through the acceleration and mass relationships below.
The upper limb is represented by two rigid segments corresponding to the upper arm and forearm. For each segment, the observed translational acceleration is obtained from the average acceleration of uniformly distributed virtual particles along the segment,

\begin{equation}
\mathbf{a}_{\mathrm{obs}}
=
\frac{1}{N}
\sum_{i=1}^{N}
\mathbf{a}_{i},
\label{eq:appendix_definition_4}
\end{equation}
where $N$ denotes the number of virtual particles.

Particle positions were defined from the segment endpoints by
\begin{equation}
\begin{gathered}
\mathbf{p}_i(t_k)=(1-u_i)\mathbf{p}_{\mathrm{prox}}(t_k)+u_i\mathbf{p}_{\mathrm{dist}}(t_k),
\\ u_i=\frac{i-1/2}{N},\quad i=1,\ldots,N,
\end{gathered}
\label{eq:segment_particles}
\end{equation}
where the proximal and distal endpoints are the shoulder and elbow for the upper arm, and the elbow and hand for the forearm. Particles are equally weighted and represent uniform sampling along the segment. Velocities and accelerations are obtained by numerical differentiation of these trajectories using the sample interval. The effective segment masses are expressed in kilograms; acceleration is expressed in meters per second squared.

For the upper arm, the model sets the dynamic component equal to the observed acceleration,

\begin{equation}
\mathbf{a}_{\mathrm{dyn}}^{\,\mathrm{UA}}
=
\mathbf{a}_{\mathrm{obs}}^{\,\mathrm{UA}},
\label{eq:appendix_definition_5}
\end{equation}
and the corresponding equivalent muscle force is defined as

\begin{equation}
\mathbf{F}_{\mathrm{muscle}}^{\,\mathrm{UA}}
=
m_{\mathrm{UA}}
\left(
\mathbf{a}_{\mathrm{dyn}}^{\,\mathrm{UA}}
-
\mathbf{g}
\right),
\label{eq:appendix_definition_6}
\end{equation}
where $m_{\mathrm{UA}}$ denotes the equivalent upper-arm mass and
$\mathbf{g}=(0,-g,0)^\mathrm{T}$ represents downward gravitational acceleration in a coordinate system with upward $y$. The vertical component therefore includes an upward gravitational compensation term. The resulting force quantity is expressed in newtons.

For the forearm, the model decomposes observed acceleration into a dynamic component and a component designated as driven by proximal motion,

\begin{equation}
\mathbf{a}_{\mathrm{obs}}^{\,\mathrm{FA}}
=
\mathbf{a}_{\mathrm{dyn}}^{\,\mathrm{FA}}
+
\mathbf{a}_{\mathrm{driven}}^{\,\mathrm{FA}}.
\label{eq:appendix_definition_7}
\end{equation}
The model-defined driven component
$\mathbf{a}_{\mathrm{driven}}^{\,\mathrm{FA}}$
is estimated by retaining elbow translation while holding the forearm direction and length fixed within short consecutive windows. If $t_b$ is the first frame of a window, the counterfactual particle trajectory is
\begin{equation}
\begin{gathered}
\mathbf{p}^{\mathrm{cf}}_i(t_k)
=\mathbf{p}_E(t_k)+u_i[\mathbf{p}_H(t_b)-\mathbf{p}_E(t_b)],
\\ t_k\ \text{within window }b.
\end{gathered}
\label{eq:forearm_counterfactual}
\end{equation}
The driven acceleration is the particle-average acceleration of this counterfactual trajectory. The residual acceleration therefore describes motion relative to the translating, locally fixed forearm configuration.
Consequently,

\begin{equation}
\mathbf{a}_{\mathrm{dyn}}^{\,\mathrm{FA}}
=
\mathbf{a}_{\mathrm{obs}}^{\,\mathrm{FA}}
-
\mathbf{a}_{\mathrm{driven}}^{\,\mathrm{FA}}.
\label{eq:appendix_definition_8}
\end{equation}
The equivalent forearm muscle force is then computed as

\begin{equation}
\mathbf{F}_{\mathrm{muscle}}^{\,\mathrm{FA}}
=
m_{\mathrm{FA}}
\left(
\mathbf{a}_{\mathrm{dyn}}^{\,\mathrm{FA}}
-
\mathbf{g}
\right),
\label{eq:appendix_definition_9}
\end{equation}
where $m_{\mathrm{FA}}$ denotes the equivalent forearm mass.

The extracted equivalent muscle force descriptor is the peak force magnitude over the movement,
\begin{equation}
F_{\mathrm{muscle}}=\max_{1\leq k\leq K}\|\mathbf{F}_{\mathrm{muscle}}(t_k)\|_2.
\label{eq:peak_equivalent_force}
\end{equation}
The same aggregation is applied separately to each segment and side.

\subsection{Gravity utilization}

Gravity utilization is a power-related ratio derived from the acceleration components defined above.
The dynamic power term is defined as

\begin{equation}
P_{\mathrm{dyn}}
=
m
\,
\mathbf{a}_{\mathrm{dyn}}
\cdot
\mathbf{v},
\label{eq:appendix_definition_10}
\end{equation}
where $\mathbf{v}$ denotes the velocity associated with the corresponding acceleration component. For the upper arm this is the particle-average velocity; for the forearm it is the observed particle-average velocity minus the counterfactual particle-average velocity. Power terms are expressed in watts.
The gravity-related power term is

\begin{equation}
P_{\mathrm{g}}
=
m
g
v_y,
\label{eq:appendix_definition_11}
\end{equation}
where $v_y$ is the upward vertical component of that velocity and $g>0$ is the magnitude of gravitational acceleration. This is the upward gravitational potential-energy rate; gravitational force power has the opposite sign. The absolute values used below make the ratio invariant to this sign convention.
Gravity utilization is finally computed as

\begin{equation}
U(t_k)=100\left[1-\frac{|P_{\mathrm{dyn}}(t_k)|}
{|P_{\mathrm{dyn}}(t_k)|+|P_{\mathrm{g}}(t_k)|+\varepsilon}\right],
\label{eq:gravity_utilization_ratio}
\end{equation}
where $\varepsilon$ is a positive stabilization constant in the same power units as the denominator. The numerical value of $U$ is expressed as a percentage. The movement-level descriptor is its temporal mean,
\begin{equation}
\overline U=\frac{1}{K}\sum_{k=1}^{K}U(t_k).
\label{eq:mean_gravity_utilization}
\end{equation}
Larger values of $U$ correspond to a smaller contribution of $|P_{\mathrm{dyn}}|$ relative to the denominator in this definition. When both power terms are zero, $U$ takes its upper value through the stabilization term; this case represents zero mechanical power rather than increased gravitational contribution.

\section*{Statements and Declarations}

\subsection*{Acknowledgements}
Portions of this research used the NTU RGB+D Action Recognition Dataset made available by the ROSE Lab at Nanyang Technological University, Singapore.

\subsection*{Competing interests}
The authors declare no conflicts of interest.

\subsection*{Ethics approval}
The study was approved by the Ethics Committee of Zhejiang Provincial Tongde Hospital (Approval No. 2025-46(K)) and the Ethics Committee of Zhejiang Hospital (Approval No. ZJHIRB-2025-227(K)).

\subsection*{Consent to participate}
Written informed consent was obtained from all participants in the clinical cohort.

\subsection*{Data availability}
The NTU RGB+D dataset is available for academic research under its official license at \url{https://rose1.ntu.edu.sg/dataset/actionRecognition/}. De-identified clinical data are available from the corresponding authors upon reasonable request, subject to applicable ethical requirements, participant consent and data protection requirements.

\subsection*{Author contributions}
Conceptualization, T.H., Q.Z., G.H. and N.M.; methodology, T.H. and Q.Z.; software, T.H., Q.Z. and H.L.; formal analysis, T.H. and Q.Z.; investigation, Y.W. and L.L.; resources, P.Y., G.H. and N.M.; data curation, Q.Z., Y.W. and L.L.; writing---original draft preparation, T.H. and Q.Z.; writing---review and editing, all authors; visualization, Q.Z.; supervision, G.H. and N.M.; project administration, G.H. and N.M. T.H. and Q.Z. contributed equally to this work.
\bibliographystyle{IEEEtran}
\bibliography{references}

\end{document}